\documentclass[10pt,twocolumn]{article}
\usepackage[margin=0.75in,columnsep=0.25in]{geometry}
\usepackage{amsmath,amssymb,bm,upgreek,mathrsfs,mathcomp}
\usepackage{graphicx,booktabs,xcolor,cite}
\usepackage{caption,placeins,titlesec}
\usepackage[colorlinks=true,linkcolor=blue,citecolor=blue,urlcolor=blue]{hyperref}
\titleformat{\section}{\normalfont\Large\bfseries\raggedright}{\thesection}{1em}{}
\newcommand{\authormark}[1]{\textsuperscript{#1}}
\newcommand{\supplement}[1]{\href{https://opticapublishing.figshare.com/articles/journal_contribution/Supplementary_document_for_Synchronous_Certification_of_Bell_Nonlocality_and_State-Independent_Contextuality_under_Measurement_Disturbance_-_8162351_pdf/35175097}{#1}}

\newcommand{\bmsection}[1]{\par\medskip\noindent\textbf{#1.}\enspace}
\begin{document}

\twocolumn[
\begin{center}
{\large\bfseries Synchronous Certification of Bell Nonlocality and State-Independent Contextuality under Measurement Disturbance\par}
\vspace{1em}

{Xianmou Wang,\authormark{1} Zhiyu Wang,\authormark{1} Liangsheng Li,\authormark{2,\ensuremath{\dagger}} Xinglei Yu,\authormark{1,3} Xinzhi Zhao,\authormark{1,4} \\ Wen-Zhao Zhang,\authormark{1} Zhen-Peng Xu,\authormark{5,\ensuremath{\ddagger}} and Chengjie Zhang\authormark{1,*}}

\par\vspace{0.7em}
{\it \small \authormark{1}School of Physical Science and Technology, Ningbo University, Ningbo 315211, China\\
\authormark{2}National Key Laboratory of Scattering and Radiation, Beijing 100854, China\\
\authormark{3}Department of Mechanical and Automation Engineering, The Chinese University of Hong Kong, Hong Kong SAR, China\\
\authormark{4}College of Physics, Nanjing University of Aeronautics and Astronautics, Nanjing 211106, China\\
\authormark{5}School of Physics, Anhui University, Hefei 230601, China}

\par\vspace{0.6em}

\end{center}
\begin{quote}
\noindent\textbf{Abstract.}
Bell nonlocality and state-independent contextuality can coexist in ideal quantum theory. A joint experimental assessment requires the measured contexts and the statistics entering both tests to be identified. We implement a joint CHSH--Peres--Mermin test on a three-qubit system encoded in two photons, and use extended contextuality to incorporate the measured marginal differences into both tests. The joint score also includes cross-context corrections for the shared observables. Its measured value reaches $J=8.446(148)$, exceeding the single-violation bound of $8$ and certifying strong coexistence in the chosen measurement scheme.
\end{quote}
\vspace{1em}
]

\section{Introduction}
Quantum theory has long fascinated physicists with its counterintuitive features, revealing profound insights into fundamental physical phenomena. Bell nonlocality and contextuality, as fundamental features of quantum theory, underpin technological advancements across diverse domains including quantum randomness~\cite{acin_2016,um_2020}, quantum computation~\cite{frembs_2018,bermejo-vega_2017,howard_2014}, quantum networks~\cite{liu_2024,villegas-aguilar_2024}, and quantum imaging~\cite{cameron_2024,dixon_2011,yang_2023}. These developments demonstrate the transformative potential of quantum phenomena in shaping next-generation technologies.

Bell nonlocality refers to correlations between measurement outcomes in spatially separated composite systems that exceed those predicted by classical physics~\cite{brunner_2014}. Bell's theorem states~\cite{bell_1964} that the predictions of quantum theory are incompatible with any classical physical theory that satisfies a natural notion of locality. Concretely, inequalities satisfied by local hidden variable (LHV) models can be violated by quantum mechanics, with the Clauser-Horne-Shimony-Holt (CHSH) inequality~\cite{clauser_1969} being the most widely used and simplest example.

\begin{figure}[t]
\centering
\includegraphics[width=\linewidth]{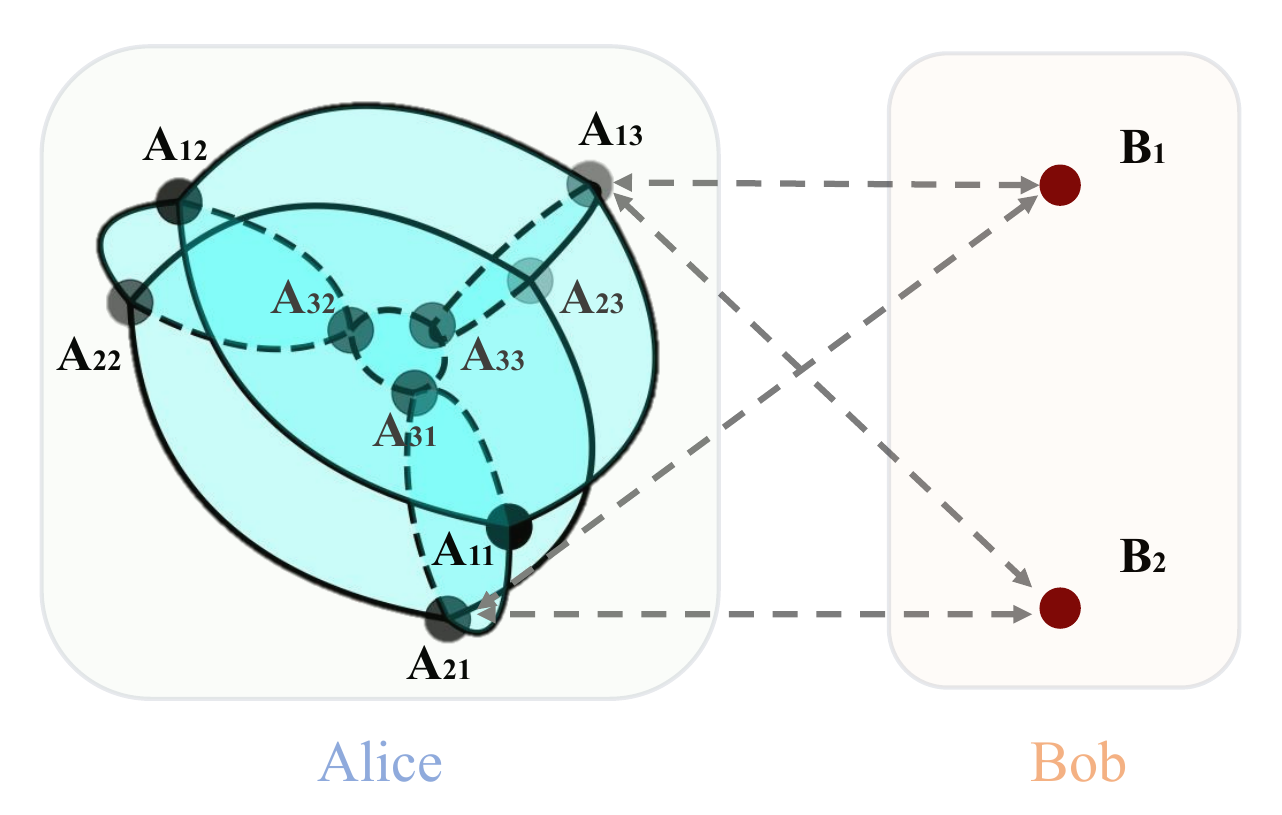}
\caption{Representation of the compatibility relations between all measurements in the experiment. Each measurement operator is represented by a dot, and the lines connecting the dots indicate compatible measurements. In the Peres-Mermin square, the compatibility relationships among Alice's nine measurements (black dots) are shown as a blue structure. The three operators in the same row or column can form jointly compatible measurements, represented by three vertices in the same light blue plane. Bob's two measurements (brown dots) are each compatible with Alice's nine measurements. The gray dashed line indicates the compatible measurements used in the experiment for testing nonlocality between Alice and Bob.}
\label{fig:compatibility}
\end{figure}

Similarly, contextuality can be seen as a generalization of nonlocality, differing in that it can also emerge in single systems~\cite{saha_2016,budroni_2022}. Due to the uncertainty relations, most physical observables in quantum mechanics cannot be measured compatibly~\cite{terracunha_2019}. A set of compatible observables is called a context, and theories that can assign values to the measurement outcomes of observables regardless of the contexts in which they are measured are known as non-contextual hidden variable (NCHV) theories. The renowned Bell-Kochen--Specker theorem asserts that it is impossible for any NCHV theory to replicate the outcomes predicted by quantum mechanics~\cite{bell_1966,kochen_1967,mermin_1993,specker_1960}. Peres~\cite{peres_1990,peres_1991} and Mermin~\cite{mermin_1990} proposed an intuitive way to prove this theorem logically, namely the Peres-Mermin square. Cabello~\cite{cabello_2008} then turned it into a statistical inequality satisfied by any NCHV theory, i.e., Cabello's inequality for Peres-Mermin square, and the violation of the Cabello inequality implies that the system possesses contextuality. It is worth mentioning that, unlike the Klyachko-Can-Binicioglu-Shumovski (KCBS) inequality~\cite{klyachko2008simple}, the quantum violation of the Cabello's inequality is independent of the state of the system.

In the extensive research on Bell nonlocality and contextuality, a variety of experimental systems have been utilized, such as photon systems~\cite{christensen_2015,huang_2013,qu_2020,qu_2021}, neutron systems~\cite{bartosik_2009}, superconducting circuits~\cite{jerger_2016}, trapped ions~\cite{kirchmair2009state,wang2022significant,zhang_2013,leupold_2018}, cold atoms~\cite{kumar_2018,yanes_2024}, and single nitrogen-vacancy centers~\cite{guo_2024,hensen_2015}. These experimental efforts have not only significantly advanced this field, but have also fundamentally deepened our theoretical understanding of quantum mechanics. Kurzy\'nski and co-workers identified a monogamy relation for the joint use of observables in the KCBS and CHSH tests, and a subsequent photonic experiment tested the corresponding trade-off~\cite{kurzynski_2014,zhan_2016}. In this setting, the entanglement needed to violate CHSH limits the coherence available for a KCBS violation, and vice versa. A later photonic experiment used a generalized Bell scenario to demonstrate simultaneous violations of the KCBS and CHSH inequalities by the same state~\cite{xue2023synchronous}.

However, the relationship between contextuality and Bell nonlocality depends on the measurement scenario, allowing us to consider a shared measurement construction in which both phenomena are manifested simultaneously as strongly as possible in the same system. Such a construction provides a setting for exploring how the two quantum resources might be used together.

With this motivation, we combine the local state-independent Peres--Mermin test with a bipartite CHSH test through two shared observables. In the ideal case, the same preparation reaches the Cabello value $6$ and the CHSH value $2\sqrt2$. To assess the joint test experimentally, we use extended contextuality, in which the context-indexed copies of each observable are coupled to agree as often as their measured marginal distributions permit~\cite{kujala2015necessary,amaral2018necessary,amaral2019characterizing,dzhafarov2020contextuality}. This approach accounts for the marginal differences that arise across measurement contexts~\cite{kirchmair2009state,szangolies2013tests,winter2014does,guhne2010compatibility} and has been used in experimental tests of contextuality~\cite{wang2022significant}. We implement the scheme with three qubits encoded in two photons. The measured joint score exceeds the single-violation bound when the observed marginal differences are incorporated, certifying coexistence in this setting.

\section{Peres-Mermin square and CHSH inequality}
The Peres-Mermin square represents nine dichotomic observables arranged in a $3\times3$ grid, as follows:
\begin{equation}
\begin{aligned}
A_{11} &= \hat{I} \otimes \hat{X}, & A_{12} &= \hat{X} \otimes \hat{I}, & A_{13} &= \hat{X} \otimes \hat{X}, \\
A_{21} &= \hat{Z} \otimes \hat{I}, & A_{22} &= \hat{I} \otimes \hat{Z}, & A_{23} &= \hat{Z} \otimes \hat{Z}, \\
A_{31} &= \hat{Z} \otimes \hat{X}, & A_{32} &= \hat{X} \otimes \hat{Z}, &A_{33} &= \hat{Y} \otimes \hat{Y}. & &
\label{EQ1}
\end{aligned}
\end{equation}
where $\hat{I}$ denotes the $2\times2$ identity matrix, and $\hat{X}$, $\hat{Y}$, $\hat{Z}$ are the standard Pauli matrices. In line with their compatibility, the observables $A_{ij}$ are measured in triples, either in one of the three rows or one of the three columns, denoted by $A^{(r)}_{ij}$ and $A^{(c)}_{ij}$, respectively.
In the extended-contextuality framework, although $A^{(r)}_{ij}$ and $A^{(c)}_{ij}$ could be assigned different values, maximal connection is assumed. That is, the joint probability for $A^{(r)}_{ij}$ and $A^{(c)}_{ij}$ to take the same value is assumed to be as large as their marginal distributions allow.
For any theory satisfying the assumption of maximal connection and assigning fixed values of either $-1$ or $1$ to these observables, the subsequent extended Cabello inequality holds~\cite{amaral2018necessary},

\begin{align}
\chi ={}& \langle A_{11}^{(r)}A_{12}^{(r)}A_{13}^{(r)} \rangle + \langle A_{21}^{(r)}A_{22}^{(r)}A_{23}^{(r)} \rangle + \langle A_{31}^{(r)}A_{32}^{(r)}A_{33}^{(r)} \rangle \nonumber \\
&  + \langle A_{11}^{(c)}A_{21}^{(c)} A_{31}^{(c)} \rangle + \langle A_{12}^{(c)}A_{22}^{(c)} A_{32}^{(c)} \rangle - \langle A_{13}^{(c)}A_{23}^{(c)} A_{33}^{(c)} \rangle  \nonumber \\
& - \sum\nolimits_{i,j=1}^3 \Delta(A_{ij}) \leq 4,
\label{UEQ2}
\end{align}
where $\Delta(A_{ij}) = |\langle A_{ij}^{(r)}\rangle - \langle A_{ij}^{(c)} \rangle|$.
For any 2-qubit system, the quantum maximum is $\chi = 6$~\cite{amselem_2009} in the ideal case.

Bell inequalities can be viewed as non-contextuality inequalities. The CHSH inequality in the language of extended contextuality is depicted as follows~\cite{kujala2015necessary}:

\begin{align}
\zeta ={}& \langle A_1^{(1)}B_1^{(1)} \rangle + \langle A_1^{(2)}B_2^{(1)} \rangle + \langle A_2^{(1)}B_1^{(2)} \rangle - \langle A_2^{(2)}B_2^{(2)} \rangle \nonumber\\
& -(\Delta(A_1) + \Delta(A_2) + \Delta(B_1) + \Delta(B_2))
 \leq 2,
\label{UEQ3}
\end{align}
where $\Delta(A_i) = | \langle A_i^{(1)}\rangle \!-\! \langle A_i^{(2)}\rangle |$ and $\Delta(B_i) = | \langle B_i^{(1)}\rangle \!-\! \langle B_i^{(2)}\rangle |$.
Let $\alpha$ denote the uncorrected sum of the four CHSH correlations in Eq.~\eqref{UEQ3}. Alice's superscript labels Bob's setting, and Bob's superscript labels Alice's row setting. The row and column copies in Eq.~\eqref{UEQ2} are indexed separately. The nonnegative corrections give $\zeta\le\alpha$, so $\zeta>2$ also implies a violation of the ordinary CHSH bound.

\begin{figure*}[t]
\centering
\includegraphics[width=0.8\linewidth]{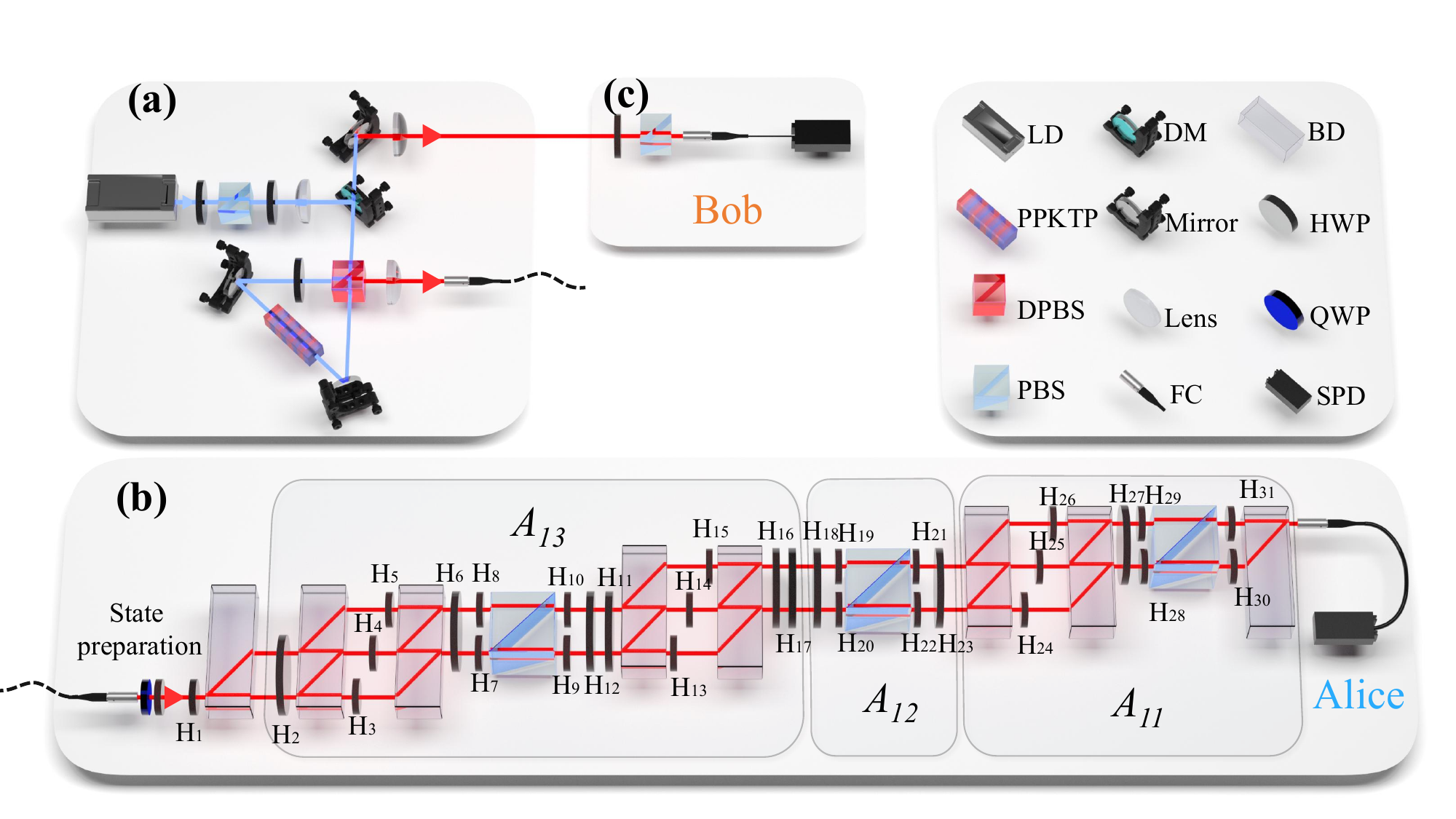}
\caption{Schematic of experimental setup. (a) A photon with a central wavelength of 405\,nm is bidirectionally pumped onto the type-II PPKTP crystal by a Sagnac interferometer to produce a pair of photons with a central wavelength of 810\,nm that are entangled in the polarization degree of freedom (DOF)~\protect\cite{shi_2004,kim_2006}. The lens serves to improve the coupling efficiency of the fiber couplers (FCs). The labeled H in the figure represents a half-wave plate (HWP). (b) On Alice's side, taking $\langle A_{11}A_{12}A_{13} \rangle$ as an example. After measuring operators with polarizing beam splitter (PBS) in each module, we reconstruct their eigenstates using HWPs and beam displacers (BDs) for subsequent module measurements. In the last module, after the measurement with PBS, photons are coupled into single-mode optical fibers through a FC. (c) On Bob's qubit system side, we utilize a HWP and a PBS to measure the polarization-encoded observables $B_1$ and $B_2$. A dichroic mirror (DM), a laser diode (LD), and single-photon detectors (SPDs) are also used.}
\label{fig:setup}
\end{figure*}

We choose $A_1=A_{13}=\hat{X}\otimes\hat{X}$, $A_2=A_{21}=\hat{Z}\otimes\hat{I}$, $B_1=(\hat{X}\!+\!\hat{Z})/\sqrt{2}$, and $B_2=(\hat{X}\!-\!\hat{Z})/\sqrt{2}$.
For the state in Eq.~\eqref{EQ4} at $\theta=22.5^\circ$, these settings give $\zeta=\alpha=2\sqrt2$ together with $\chi=6$ in the ideal limit (\supplement{Section 1.B of the Supplementary Materials}). Alice obtains $A_1$ and $A_2$ from the first and second rows, respectively, with the same local implementation for each of Bob's settings.
The detailed relations of the measurement compatibility between operators are illustrated in Fig.~\ref{fig:compatibility}.

For the observables shared by the two tests, we define the joint score
\begin{equation}\label{eq:ineq_final}
\begin{aligned}
 \textcolor{black}{J} &\mathrel{\textcolor{black}{\equiv}} \chi+\zeta-2\left[\widetilde\Delta(A_1,A_{13})
          +\widetilde\Delta(A_2,A_{21})\right],\\
 \textcolor{black}{J} &\overset{\mathrm{NCHV}}{\leq}6,\qquad
 \textcolor{black}{J} \overset{\mathrm{SV}}{\leq}8,
\end{aligned}
\end{equation}
where $\widetilde\Delta(A_1,A_{13})=\min_{f\in\{\min,\max\}}|f(A_1)-f(A_{13})|$, and the second term is defined analogously. Here $f(A)$ denotes the minimum or maximum of the expectation values of the context-indexed copies of $A$. NCHV denotes the extended-noncontextual model for the combined measurement scenario. SV denotes the case in which at most one component inequality is violated. Thus $J>8$ establishes both component violations.
The proof is in \supplement{Section 1.A of the Supplementary Materials}.

\section{Experimental setup}

We encode three logical qubits in the two photons of Fig.~\ref{fig:setup}. Alice performs the Peres--Mermin test on the polarization and spatial qubits of one photon. Bob measures the polarization qubit of the other photon. This bipartition places both Peres--Mermin qubits on Alice's side and lets the CHSH test correlate her shared settings with Bob's measurements.
 A Sagnac ring interferometer and type-II spontaneous parametric down-conversion (SPDC) in a periodically poled potassium titanyl phosphate (PPKTP) crystal generate two-bit polarization-entangled photon pairs. The Sagnac ring interferometer comprises a dual-color polarizing beam splitter (DPBS), dual-color half-wave plate (DHWP), and mirrors. The three-qubit system extends this two-qubit entanglement, with one photon's state encoded in polarization and the other in a combination of polarization and spatial degrees of freedom. After passing through the BD in the state preparation module, this photon transitions from the polarization-encoded states $|H\rangle$ and $|V\rangle$ to the combined polarization-spatial states $|Hh\rangle$ and $|Vv\rangle$. The quantum state bases are encoded as $\{|H\rangle=|0\rangle,|V\rangle=|1\rangle,|h\rangle=|0\rangle,|v\rangle=|1\rangle\}$, where `H' and `V' correspond to the horizontal and vertical polarizations, respectively, while `h' and `v' indicate the lower and the upper spatial paths of the photons. We have meticulously constructed a series of three-qubit states, denoted as $|\Psi\rangle$, following the definition outlined in Eq.~\eqref{EQ4}:
\begin{equation}
|\Psi(\theta)\rangle = \cos(2\theta)|000\rangle +\sin(2\theta)|111\rangle,
\label{EQ4}
\end{equation}

\begin{figure*}[t]
\centering
\includegraphics[width=0.8\linewidth]{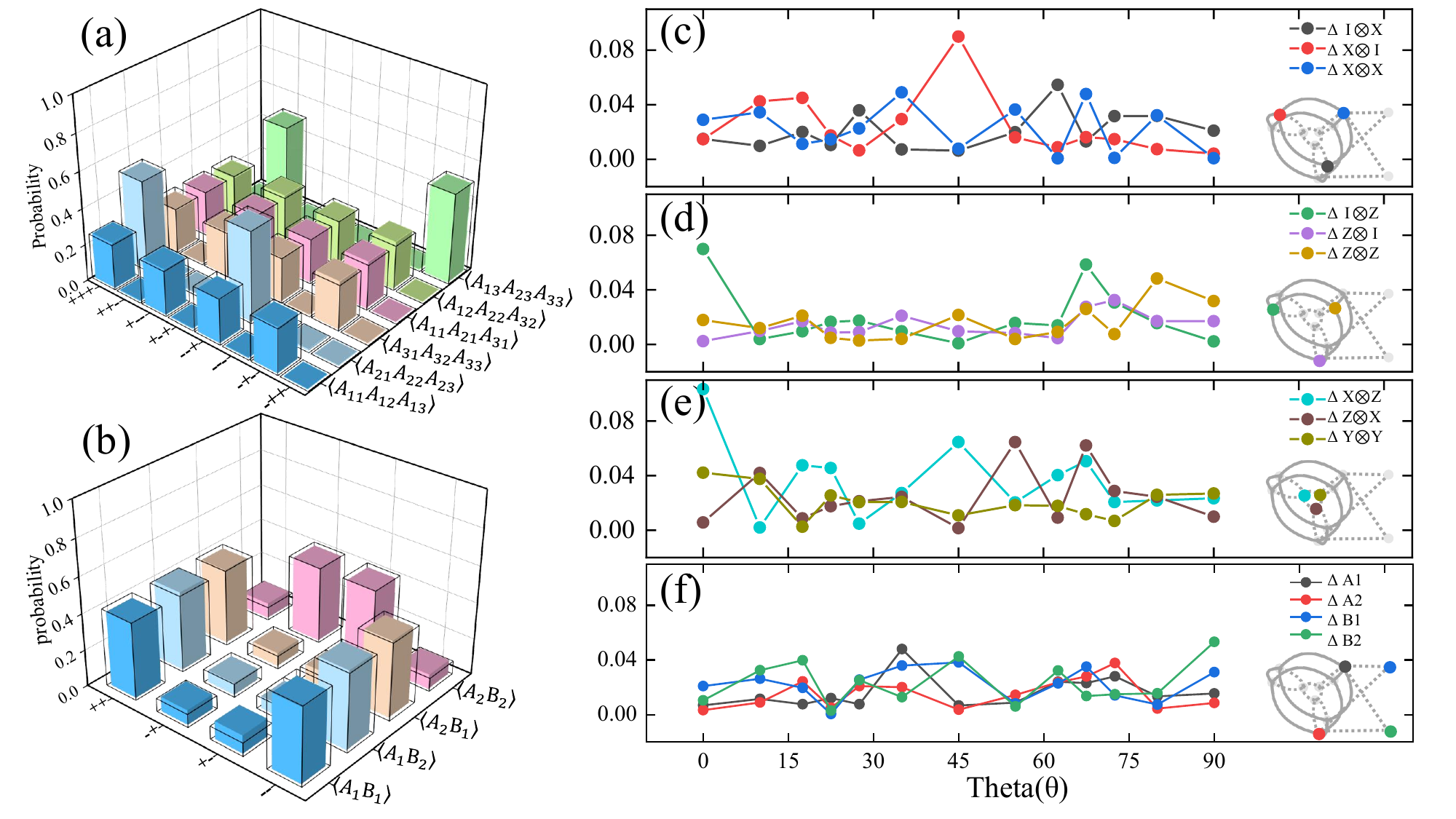}
\caption{Experimental data structure of Peres-Mermin square and CHSH inequality. For the Peres-Mermin square measurement, there are six contexts, each involving three mutually compatible observables with eight possible joint outcomes. Figure (a) shows the probability distributions of these outcomes for the six contexts in the Cabello inequality when $\theta$ is $22.5^\circ$, with the Z axis representing the probabilities of the corresponding outcomes. Colored bars indicate experimental values, whereas framed bars denote theoretical values. Similarly, Figure (b) presents the probability distributions of the outcomes for the four measurement settings in the CHSH inequality when $\theta$ is $22.5^\circ$. Figures (c), (d), and (e) display the marginal discrepancies quantified by the nine $\Delta$ values for the Cabello inequality under the extended-contextuality framework for different input states. Figure (f) shows the marginal discrepancies quantified by the $\Delta(A_i)$ and $\Delta(B_i)$ values for the CHSH inequality under the extended-contextuality framework for different input states. Each discrepancy is the absolute difference between the marginal expectation values of the same observable in its two measurement contexts. In the experiment, the selected $\theta$ values, from left to right, are $0^\circ$, $10^\circ$, $17.5^\circ$, $22.5^\circ$, $27.5^\circ$, $35^\circ$, $45^\circ$, $55^\circ$, $62.5^\circ$, $67.5^\circ$, $72.5^\circ$, $80^\circ$ and $90^\circ$.}
\label{fig:data-structure}
\end{figure*}

\begin{table}[h]
\centering
\begingroup\color{black}\footnotesize
\captionsetup{labelfont+={color=black},textfont+={color=black}}
\caption{Measured contexts and their contributions to the two tests.}
\label{tab:main-contexts}
\renewcommand{\arraystretch}{1.15}
\setlength{\tabcolsep}{5pt}
\begin{tabular}{cccc}
\toprule
Full context & Distribution & PM term & CHSH term\\
\midrule
$(R_1,B_1)$ & $p_1^{(r_1)}$ & $\langle R_1\rangle$ & $\langle A_1^{(1)}B_1^{(1)}\rangle$\\
$(R_1,B_2)$ & $p_2^{(r_1)}$ & -- & $\langle A_1^{(2)}B_2^{(1)}\rangle$\\
$(R_2,B_1)$ & $p_1^{(r_2)}$ & $\langle R_2\rangle$ & $\langle A_2^{(1)}B_1^{(2)}\rangle$\\
$(R_2,B_2)$ & $p_2^{(r_2)}$ & -- & $-\langle A_2^{(2)}B_2^{(2)}\rangle$\\
$(R_3,T)$ & $p_{\varnothing}^{(r_3)}$ & $\langle R_3\rangle$ & --\\
$(C_1,T)$ & $p_{\varnothing}^{(c_1)}$ & $\langle C_1\rangle$ & --\\
$(C_2,T)$ & $p_{\varnothing}^{(c_2)}$ & $\langle C_2\rangle$ & --\\
$(C_3,T)$ & $p_{\varnothing}^{(c_3)}$ & $-\langle C_3\rangle$ & --\\
\bottomrule
\end{tabular}
\endgroup
\end{table}

By fine-tuning the angle of the half-wave plate (HWP), we can accordingly modify the angle $\theta$, enabling the preparation of a diverse set of 13 unique states. The angle settings for $\theta$ can be found in Fig.~\ref{fig:data-structure}.

Alice's measurements are implemented by cascaded modules, each of which realizes one observable and can be configured to measure either $+1$ or $-1$, yielding $2^3=8$ possible joint outcomes. Each result is associated with $+1$ or $-1$ to obtain experimental values for the corresponding rows or columns. We take $A_{13}A_{12}A_{11}$ as an example. In the first module $A_{13}=\hat{X}\otimes\hat{X}$, $H_{2}$ projects $\hat{X}$ (polarization) eigenstates into the $|H\rangle$ and $|V\rangle$ polarization modes. Then, two BDs and $H_{3-5}$ split the beam and combine photons with the same polarization into one path, swapping information between spatial and polarization modes. After $\hat{X}$(spatial) is projected by $H_{6}$, operator eigenvalues are measured using $H_{7,8}$ and PBS. Finally, $H_{9-17}$ and two BDs reconstruct the corresponding eigenstates. In module $A_{12}=\hat{X} \otimes \hat{I}$, the spatial mode remains unchanged. Only the projection of polarization information is needed, so BDs are unnecessary for swapping spatial and polarization information. After rotating with $H_{18}$, we perform measurements using $H_{19-20}$ and PBS, and then use $H_{21-23}$ to restore the corresponding eigenstate. In the final module $A_{11}=\hat{I}\otimes\hat{X}$, the polarization mode remains unchanged. $H_{24-26}$ and BDs are used to swap information, and $H_{27-29}$ is utilized to project $\hat{X}$(spatial). Finally, $H_{30-31}$ and a BD are employed to collect the resulting photons. On Bob's side, an HWP and a PBS can be used for measuring the polarization mode. Specific unitary quantum processes and angle settings are detailed in \supplement{Section 2 of the Supplementary Materials}.

\begin{figure*}[t]
\centering
\includegraphics[width=0.8\linewidth]{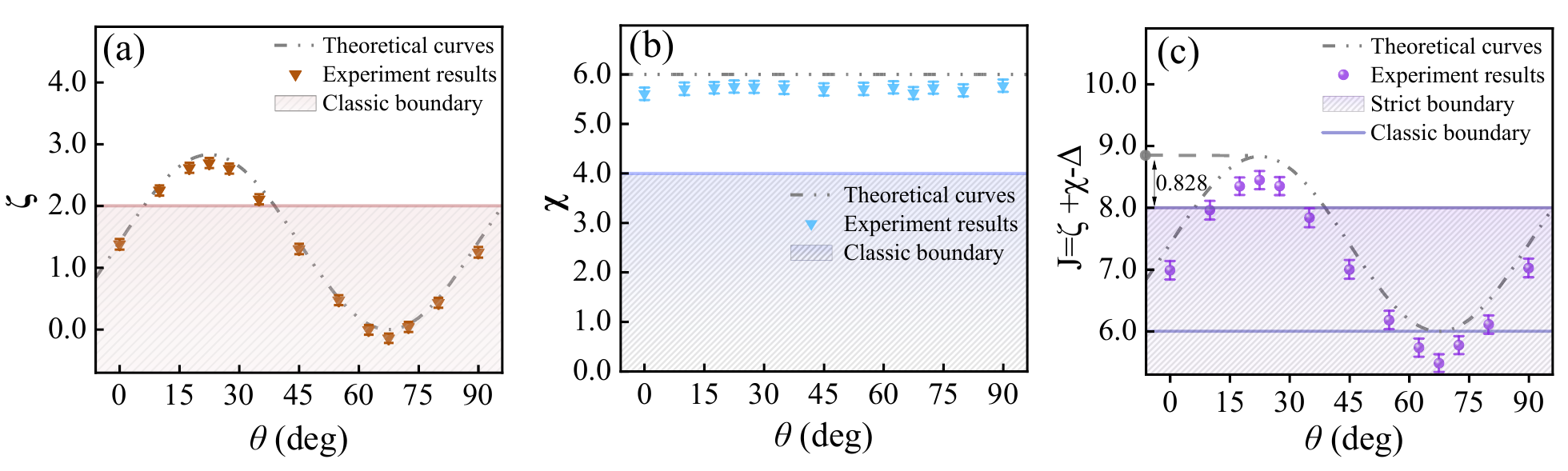}
\caption{Experimental results. (a) The theoretical CHSH expectation value for this series of states varies periodically with $\theta$. The classical bound remains fixed at $2$. Specifically, when $\theta$ is set to $22.5^\circ$, the state becomes a three-qubit Greenberger-Horne-Zeilinger (GHZ) state, and the theoretical CHSH expectation value reaches Tsirelson's bound. (b) Violation of the Cabello inequality. Tests were conducted on the $\chi$ values of 13 distinct quantum states. The blue area indicates the classical threshold. The inverted triangles represent the experimental results for $\chi$. (c) The joint score $J$ defined in Eq.~\eqref{eq:ineq_final}. The black dashed line represents the boundary given by quantum theory, while the purple line indicates the boundary provided by NCHV theories. The lavender region illustrates the theoretical boundary when only one of contextuality or non-locality is observed. The thresholds $6$ and $8$ denote the NCHV and single-violation bounds, respectively. The error bars denote the statistical standard deviation, calculated based on error propagation theory.}
\label{fig:results}
\end{figure*}

The first and second Peres--Mermin row measurements implement $A_1=A_{13}$ and $A_2=A_{21}$ for the CHSH test. For each row, Bob's settings $B_1$ and $B_2$ are acquired separately; the $B_1$ records are used both for the corresponding CHSH correlation and, after marginalizing Bob's outcome, for the Peres--Mermin row correlation.
Table~\ref{tab:main-contexts} summarizes the measured contexts and the corresponding correlations. $R_i$ and $C_j$ denote the $i$th row and $j$th column of the Peres--Mermin square, and $T$ denotes Bob's coincidence detection without a polarization measurement. The bracketed row and column symbols in the table denote the corresponding triple correlations. The distributions are defined in \supplement{Section 2.C of the Supplementary Materials}.

To simplify the experiment, no measurements were performed on Bob's side when measuring the remaining contexts $R_3$, $C_1$, $C_2$, and $C_3$. Avalanche photodiodes (APDs) detected the photons, and the coincidence counts between Alice and Bob were recorded as photon counts. Given the photon loss during their passage through the BDs and wave plates, the total photon count is calculated as the sum of all coincidence counts, thereby ensuring normalization.

\section{Experimental data and results}

Figures~\ref{fig:data-structure}(a) and (b) show the joint outcome distributions used for the Cabello and CHSH scores at $\theta=22.5^\circ$, respectively. Figures~\ref{fig:data-structure}(c)--(f) show the measured marginal differences over all prepared states. These differences enter the two component corrections and quantify the departures from ideal nondisturbance.

Figure~\ref{fig:results}(a) shows the corrected CHSH component score $\zeta$ in Eq.~\eqref{UEQ3}. The $\zeta$ values for $|\Psi(\theta)\rangle$ with $\theta$ at five points ranging from $10^\circ$ to $35^\circ$ significantly exceeded the classical threshold. The most extreme case was $|\Psi(\theta=22.5^{\circ})\rangle$, which surpassed the classical boundary by 8.5 standard deviations.

We test the state-independent Cabello prediction across the 13 prepared states. As shown in Fig.~\ref{fig:results}(b), the measured $\chi$ values range from $5.609(124)$ to $5.773(124)$, with the largest exceeding the bound of $4$ by $14.2$ standard deviations.

The shared measurements give both ideal quantum maxima at $\theta=22.5^\circ$, where $J_{\rm id}=6+2\sqrt2\simeq8.828$. Figure~\ref{fig:results}(c) presents the joint test. The measured score $J$ peaks at $8.446(148)$ at the same angle and exceeds $8$ at two other settings. By Eq.~\eqref{eq:ineq_final}, this establishes simultaneous violations with the measured marginal differences included.

Potential error sources encompass the imperfections in the entangled-state preparation, discrepancies in the BDs for horizontal and vertical polarizations, and inaccuracies of the wave plates. The experiment's entangled photon pair fidelity is roughly 98\%, the wave plates' precision is around $\pm1^\circ$, and the visibility of the interference between the BDs is approximately 99\%. Given that photon loss opens a detection efficiency loophole, we adopt the fair-sampling assumption, which posits that the selected coincidence events are an unbiased reflection of the complete dataset. The impact of extended contextuality on the experimental results, together with the statistical error analysis, is elaborated in the \supplement{Supplementary Materials}; all reported uncertainties are one-standard-deviation errors obtained by propagating the Poissonian photon-counting statistics through the corresponding expressions.

\section{Discussion}
Our experiment demonstrates that the coexistence of Bell nonlocality and contextuality can be certified even when the disturbance between different implementations of compatible observables is rigorously modeled using the extended-contextuality framework. This finding unambiguously expands the correlation landscape accessible in quantum mechanics and prompts the question: What applications can arise from this certified coexistence?

One natural direction is to investigate whether future device-independent security proofs relying on both CHSH and Cabello violations can use these correlations concurrently rather than treating them as competing resources. Specifically, the difference terms $\Delta(\cdot)$ in the combined inequality~\eqref{eq:ineq_final} provide experimentally accessible information about disturbances affecting compatible observables. In a future device-independent quantum key distribution (DIQKD) setting, real-time monitoring of these terms could potentially assist the diagnosis of measurement imperfections while the CHSH value certifies nonlocal correlations~\cite{bechmann-pasquinucci_2003,zhen_2023}. Whether such a combined witness can improve key rates or noise tolerance compared with recently proposed magic-square DIQKD schemes~\cite{zhen_2023} remains an open question.

Beyond cryptography, this simultaneous violation also motivates investigating whether joint certification can strengthen randomness guarantees~\cite{das_2024,um_2013,chitambar_2016,pironio_2010}. A randomness-expansion protocol incorporating both $\langle\chi\rangle$ and $\langle\zeta\rangle$ into an entropy-accumulation analysis could, in principle, provide bounds beyond those obtained from either witness alone, but quantifying such an advantage requires a dedicated analysis. Another avenue involves the cost of classical simulation. It is known that the contextual correlations of the Peres-Mermin square can be simulated by a classical automaton with a memory cost of $\log_2(10)$ bits~\cite{kleinmann_2011}, whereas CHSH correlations can be simulated with a single bit of communication. However, in our setup, the same photon pair must pass both tests concurrently; thus, a universal classical model must replicate the full statistics while adhering to the compatibility graph in Fig.~\ref{fig:compatibility}. It is therefore natural to ask whether these interlaced constraints increase the overall classical simulation cost; establishing such a cost is left for future work. Nevertheless, the state-independent nature of the Peres-Mermin square ensures that this concurrent test does not impose any additional restriction on the quantum state in the verification, since the corresponding Cabello's inequality is violated for every input state.

In summary, the certified coexistence of Bell nonlocality and state-independent contextuality expands the toolkit of useful quantum correlations. The integrated CHSH-Cabello witness suggests possible future directions for randomness certification, noise diagnostics, and device-independent protocols. We anticipate that it may also provide a useful setting for the resource-theoretic characterization of multiparticle quantum networks.

\bmsection{Funding}
National Natural Science Foundation of China (62475127, 12305007, 92676108, 12675010); Zhejiang Provincial Natural Science Foundation of China (LZ25A040006); Anhui Provincial Natural Science Foundation (2308085QA29, 2508085Y003).

\bmsection{Disclosures}
The authors declare no conflicts of interest.

\bmsection{Data Availability}
Data underlying the results presented in this paper are available from the corresponding author upon reasonable request.

\bmsection{Supplemental Document}
See \supplement{Supplement 1} for supporting content.

\FloatBarrier
\noindent\textsuperscript{\ensuremath{\dagger}} Electronic address: \href{mailto:liliangshengbititp@163.com}{liliangshengbititp@163.com}\\
\textsuperscript{\ensuremath{\ddagger}} Electronic address: \href{mailto:zhen-peng.xu@ahu.edu.cn}{zhen-peng.xu@ahu.edu.cn}\\
\textsuperscript{*} Electronic address: \href{mailto:zhangchengjie@nbu.edu.cn}{zhangchengjie@nbu.edu.cn}
\medskip
\bibliography{references}

\end{document}